# Numerical Study of Bulk Superconducting Magnet-Guided Magnetic Catheters for Deep-Body Interventions

Zhenyang Xu, Ali Kafash Hoshiar, *Senior Member, IEEE*, Christos Bergeles, *Senior Member, IEEE*, Tayebeh Mousavi, *Member, IEEE*, Mark D. Ainslie, *Senior Member, IEEE*

***Abstract*—Magnetic catheter navigation in deep-body interventions is limited by the magnetic flux density and field gradient achievable with conventional magnetic sources. This study numerically investigates the use of bulk superconducting magnets for long-range magnetic catheter actuation. A coupled electromagnetic–mechanical simulation framework is developed and validated against previously reported magnetic catheter experiments and simulations. A bulk superconducting magnet with a radius of 17 mm and a thickness of 14 mm is compared with a permanent magnet of the same dimensions at a magnet-to-catheter distance of 100 mm. Under fully magnetised conditions, the bulk superconducting magnet produces catheter deflection angles approximately 2.6 and 4.6 times those obtained using the permanent magnet at operating temperatures of 70 and 60 K, respectively. The results demonstrate the potential of bulk superconducting magnets to extend the effective working range of magnetic catheter actuation and provide a basis for future high-field magnetic robotic systems for deep-body minimally invasive interventions.**

***Index Terms*—Applied superconductivity, bulk superconducting magnet, magnetic medical robot, magnetic catheter, numerical simulation**

## I. INTRODUCTION

MAGNETIC medical robots are an emerging class of medical robotic systems that can be wirelessly actuated by external magnetic fields without onboard power [1], [2]. This capability enables access to confined anatomical regions that are difficult to reach using conventional approaches and offers new opportunities for minimally invasive diagnosis and therapy, including targeted delivery, local intervention, and biopsy [3].

Magnetic catheter robots are among the most promising magnetic robotic platforms for interventional therapy, with potential applications in navigating and treating stenotic coronary, cerebral, neurovascular, and peripheral vessels. Conventional catheter-based interventions rely heavily on the skill and experience of clinicians, whereas magnetic actuation may enable more reproducible and precise catheter navigation while potentially improving procedural safety [4]. A detailed description of representative magnetic catheter systems and their control can be found in the work of Kim et al. [5]. and the accompanying video demonstrations.

Current magnetic actuation systems for magnetic catheter robots are primarily based on permanent magnets and electromagnets. Their main advantages and limitations are summarised in Table I [6], [7], [8].

TABLE I
COMPARISON OF MAGNET TYPES FOR MAGNETIC CATHETER ACTUATION [6], [7], [8]

| Magnet Type | | Advantages | Limitations |
| --- | --- | --- | --- |
| Permanent magnet | Single | •Simple structure<br>•Easy to fabricate and manipulate | • Low magnetic flux density and field gradient |
| | Array | •Relatively high magnetic flux density and field gradient | •Some configurations are complex in design |
| | Robotic tunable end-effector | •Adjustable field distribution through robotic positioning<br>•Flexible and programmable actuation | •Increased mechanical and control complexity<br>•Requires robotic positioning and calibration |
| Electromagnet | | •Higher magnetic flux density and field gradient<br>•Magnetic flux density and field gradient can be actively controlled by adjusting the current | •Continuous energy consumption<br>•Heat generation<br>•Typically bulky system architecture |
| Bulk superconducting magnet | | •High trapped magnetic flux density and gradient<br>•No continuous excitation current after magnetisation<br>•Potentially extended working distance | •Cryogenic cooling required<br>•Magnetisation process required<br>•Additional system complexity |

The magnetic torque and force acting on a magnetic catheter can generally be expressed as following equations [9].

$$\boldsymbol{\tau} = \mathbf{m} \times \mathbf{B} \tag{1}$$

$$\mathbf{F} = \nabla(\mathbf{m} \cdot \mathbf{B}) \tag{2}$$

Manuscript receipt and acceptance dates will be inserted here. This work was supported by China Scholarship Council (No. 202306420016) and Research Training Support Grant (RTSG) from the Faculty of Natural, Mathematical and Engineering Sciences, King's College London. *(Corresponding author: Zhenyang. Xu.)*

Zhenyang Xu, Tayebeh Mousavi and Mark D. Ainslie are with the Department of Engineering, King’s College London, London WC2R 2LS, U.K. (e-mail: zhenyang.xu@kcl.ac.uk, tayebeh.mousavi@kcl.ac.uk, mark.ainslie@kcl.ac.uk).

Ali Kafash Hoshiar is with the School of Computer Science and Electronic Engineering, University of Essex, Wivenhoe Park, Colchester CO4 3SQ, U.K. (e-mail: a.kafashhoshiar@essex.ac.uk)

Christos Bergeles is with the School of Biomedical Engineering & Imaging Sciences, Faculty of Life Sciences & Medicine, King’s College London, London SE1 7EU, U.K. (e-mail: christos.bergeles@kcl.ac.uk).

where **m** is the magnetic moment of the embedded magnet **B** is the magnetic flux density. These relationships show that magnetic catheter actuation depends strongly on both the magnetic flux density and its spatial gradient. However, the magnetic fields generated by conventional permanent magnets and electromagnets decrease rapidly with increasing working distance. Consequently, the available magnetic flux density and field gradient may become insufficient at deep anatomical locations, limiting the effective workspace and actuation capability of these systems.

where **m** is the magnetic moment of the embedded magnet **B** is the magnetic flux density. These relationships show that magnetic catheter actuation depends strongly on both the magnetic flux density and its spatial gradient. Although clinically deployed large-scale magnetic navigation systems demonstrate that magnetic actuation at substantial anatomical depths is feasible, achieving sufficiently strong and controllable magnetic flux density and field gradients typically requires bulky and complex actuation infrastructure. This can increase system size, energy requirements, cost, and the demands on clinical integration, thereby limiting the accessibility and flexibility of such systems.

To explore an alternative high-field actuation approach, this study investigates the feasibility of using the high trapped magnetic flux density generated by bulk superconducting magnets for long-range magnetic catheter actuation. A numerical simulation framework is developed in COMSOL Multiphysics to couple the magnetic field generated by a fully magnetised bulk superconductor with the mechanical deformation of a magnetic catheter. The performance of bulk superconducting magnets at different operating temperatures is compared with that of a permanent magnet of the same dimensions. The results provide an initial quantitative assessment of the potential of bulk superconducting magnets for magnetic catheter actuation over extended working distances.

## II. THEORETICAL FRAMEWORK

### *A. Model Description*

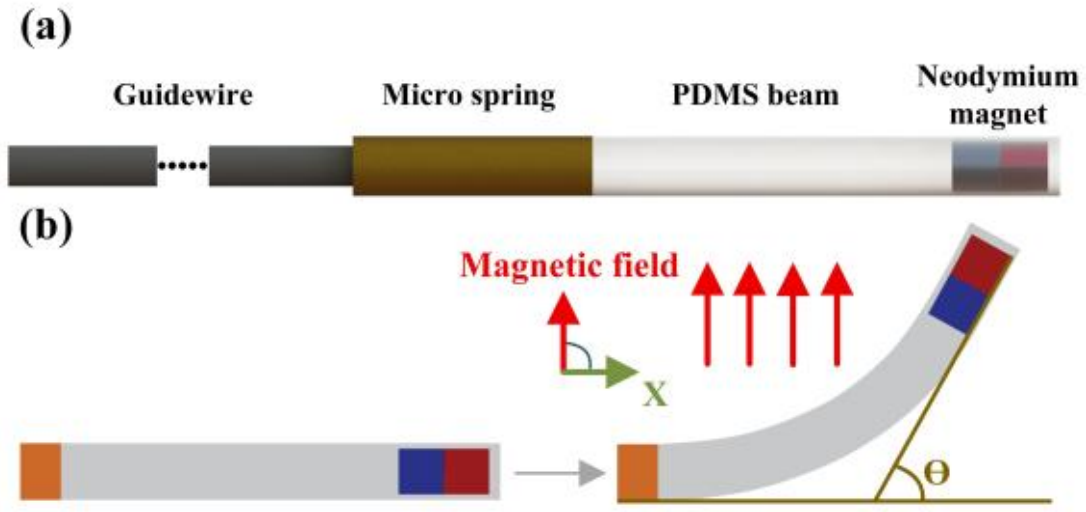

**Fig. 1**. (a) Schematic structure of the magnetic catheter [10]. (b) Magnetic catheter deflection under an applied magnetic field.

Fig. 1 a shows the geometry of the magnetic catheter developed by Jeon et al [10]. Under an applied magnetic field, the catheter bends towards the field direction, as illustrated in Fig. 1 b. The PDMS beam and embedded neodymium magnet constitute the primary deformable and magnetically actuated components; therefore, the finite element model focuses on this section of the catheter. The corresponding geometric parameters and material properties are summarised in Table II [10].

TABLE II
ASSUMED PARAMETER VALUES IN THE SIMULATIONS [10]

| **Property** | **PDMS** | **Magnet** |
| --- | --- | --- |
| Relative permeability | 1 | 1.05 |
| Remanence flux density (T) | - | 1.43 |
| Poisson’s ratio | 0.49 | 0.24 |
| Young’s modulus (Pa) | $7.5 \times 10^5$ | $1.6 \times 10^{11}$ |
| Density ($kg/m^3$) | 970 | 7500 |
| Diameter (μm) | 500 | 400 |
| Length (μm) | 3900 | 800 |

A schematic of the bulk-superconducting-magnet-guided catheter system is shown in Fig. 2 a. The bulk superconducting magnet has a radius of 17 mm and a thickness of 14 mm. The distance from the centre of its lower surface to the catheter deflection centre O is denoted by $d$, while the orientation of the bulk magnet relative to O is denoted by the rotation angle $\alpha$. The resulting catheter deflection is characterised by the angle $\theta$. The $J_c(B, T)$ characteristics of the 15 wt% Ag *Gd-Ba-Cu-O* bulk superconductor are shown in Fig. 2 b, obtained by fitting the experimental data reported by Ainslie et al. [11].

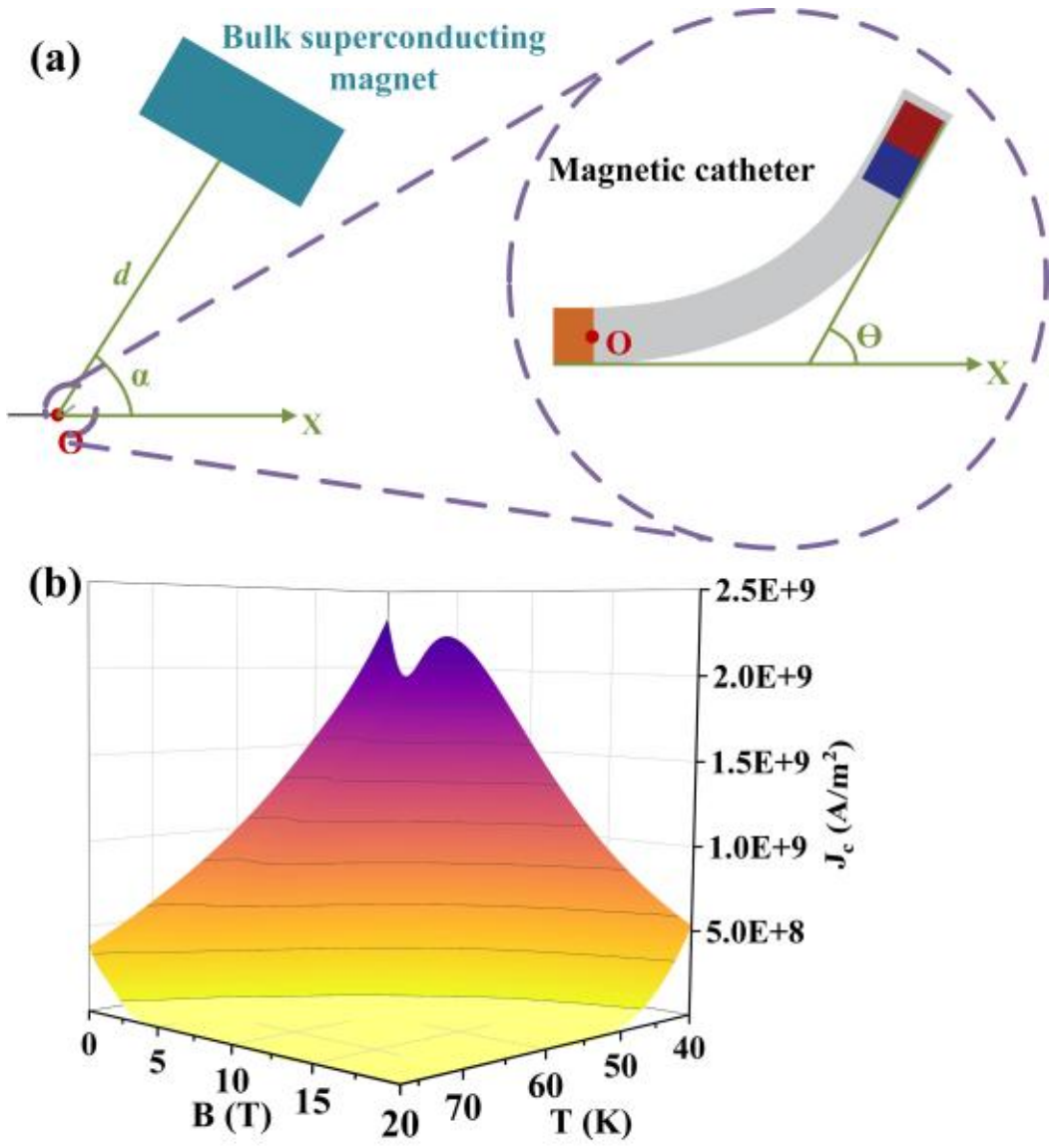

**Fig. 2**. (a) Schematic of magnetic catheter actuation using a bulk superconducting magnet. (b) $J_c(B, T)$ characteristics of the bulk superconducting material [11].

The numerical framework consists of two sequential models. First, a 2D axisymmetric model was developed using the Magnetic Fields interface in the COMSOL AC/DC Module to calculate the magnetic field generated by the fully magnetised bulk superconducting magnet. Owing to the large difference in characteristic dimensions between the bulk magnet and the magnetic catheter, a direct fully coupled model would require a highly nonuniform mesh and substantially increase the computational cost. Therefore, a sequential one-way coupling strategy was adopted.

The magnetic field distribution along the axial cross-section of the bulk superconducting magnet, obtained from the 2D axisymmetric model, was then imported into a 2D planar catheter model and used as the background magnetic field in the Magnetic Fields, No Currents interface. The magnetic field acting on the embedded neodymium magnet was calculated using this interface, while the Solid Mechanics interface was used to determine the resulting deformation of the PDMS beam. A Moving Mesh interface was additionally employed to accommodate the catheter deformation. This approach avoids simultaneously solving the bulk superconducting magnet and the deforming catheter, thereby reducing the computational cost.

All simulations were performed on a workstation equipped with an Intel Core i9-10980XE CPU at 3.00 GHz, an NVIDIA RTX A2000 GPU, 128 GB RAM, and Windows 11 64-bit.

## *B. Governing Equations in the Simulation*

The electromagnetic behaviour of the bulk superconducting magnet is governed by Ampère’s law and current conservation:

$$\nabla \times \mathbf{H} = \mathbf{J} \tag{3}$$

$$\nabla \cdot \mathbf{J} = 0 \tag{4}$$

where $\mathbf{H}$ is the magnetic field strength and $\mathbf{J}$ is the current density.

The bulk superconducting magnet is assumed to be fully magnetised, with flux creep neglected [12]. Under this assumption, the peak trapped magnetic flux density can be estimated using Bean’s critical-state model together with the Biot–Savart law:

$$B_{\mathrm{T}} = k\mu_0 J_{\mathrm{c}} a \tag{5}$$

$$k = \frac{t}{2a} \ln\left(\frac{a}{t} + \sqrt{1 + \left(\frac{a}{t}\right)^2}\right) \tag{6}$$

where $B_{\mathrm{T}}$ is the peak trapped magnetic flux density at the centre of the bulk surface, $\mu_0$ is the permeability of free space, and $J_{\mathrm{c}}$ is the critical current density. The geometric correction factor $k$ depends on the bulk radius $a$ and thickness $t$.

The magnetic flux density in the surrounding domain is determined from

$$\nabla \cdot \left(\mu_0 \mu_{\mathrm{r}} (\mathbf{H} + \mathbf{M})\right) = 0 \tag{7}$$

where $\mu_{\mathrm{r}}$ is the relative permeability and $\mathbf{M}$ is the magnetisation. In the air surrounding the catheter and bulk superconductor, $\mathbf{M} = 0$, and the constitutive relationship reduces to

$$\mathbf{B} = \mu_0 \mu_{\mathrm{r}} \mathbf{H} \tag{8}$$

## *C. Model validation*

To ensure the accuracy of the developed numerical model, the numerical framework was validated in two stages: validation of the bulk superconducting magnet model and validation of the magnetic-field-induced catheter deflection model.

The modelling approach used for the fully magnetised bulk superconducting magnet has been described in previous studies [13], [14] and is therefore not repeated here.

The catheter deflection model was validated against the numerical and experimental results reported by Jeon et al. [10]. A corresponding 2D planar catheter model was established using the reported geometry and material properties, and uniform background magnetic fields matching those used by Jeon et al. were subsequently applied.

An example obtained under a background magnetic flux density of 15 mT at a field direction of 90° is shown in Fig. 3 a, for which the calculated catheter deflection angle was 48.4°. The model was further evaluated at 15 and 10 mT, with the field direction varied from 30° to 170°. As shown in Fig. 3 b and c, the present results agree well with both the numerical and experimental data reported by Jeon et al. [10]. Small differences are observed at several field orientations, particularly at larger deflections, which may be associated with differences in the numerical implementation and adopted material parameters. Overall, the agreement demonstrates that the present model can reproduce the magnetic-field-dependent bending behaviour of the catheter with sufficient accuracy for the subsequent comparative study.

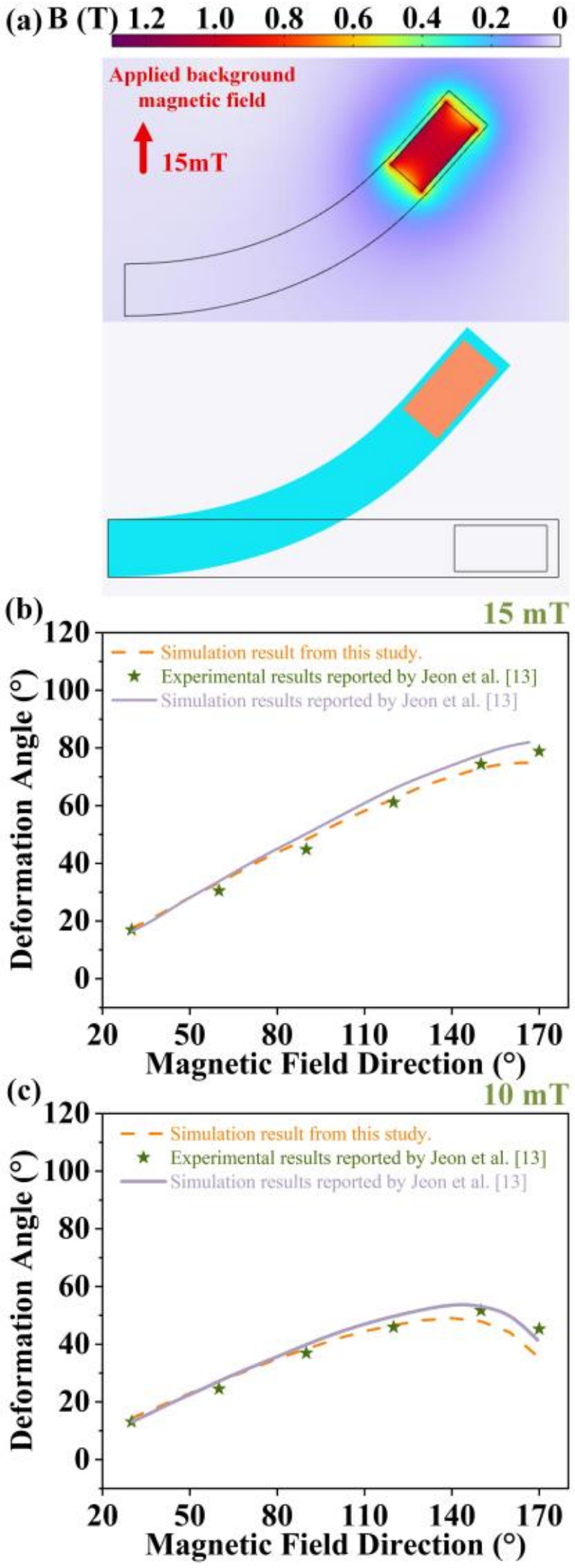

**Fig. 3**. (a) Simulated magnetic catheter deflection under a uniform background magnetic field. Comparison of the present model with the numerical and experimental results of Jeon et al. [10] at different field directions for magnetic flux densities of (b) 15 mT and (c) 10 mT,

## III. RESULTS AND DISCUSSION

### *A. Effect of Operating Temperature on Magnetic Catheter Deflection*

In this work, the magnetic catheter deflection produced by a bulk superconducting magnet was compared with that generated by a permanent magnet of identical dimensions. For the bulk superconducting magnet, fully magnetised conditions at operating temperatures of 77, 70, and 60 K were considered.

Fig. 4 compares the magnetic flux density distributions of the permanent magnet and the fully magnetised bulk superconducting magnet at 70 K. The permanent magnet exhibits a comparatively uniform flux density near the centre of its top surface, with a value of approximately 0.44 T. In contrast, the field generated by the bulk superconducting magnet is strongly concentrated near the centre and decreases towards the radial edges. The peak surface flux density reaches approximately 3.2 T at the centre of the bulk magnet. Therefore, the centre value of the top-surface flux density is used hereafter as a representative parameter for comparing the different magnets.

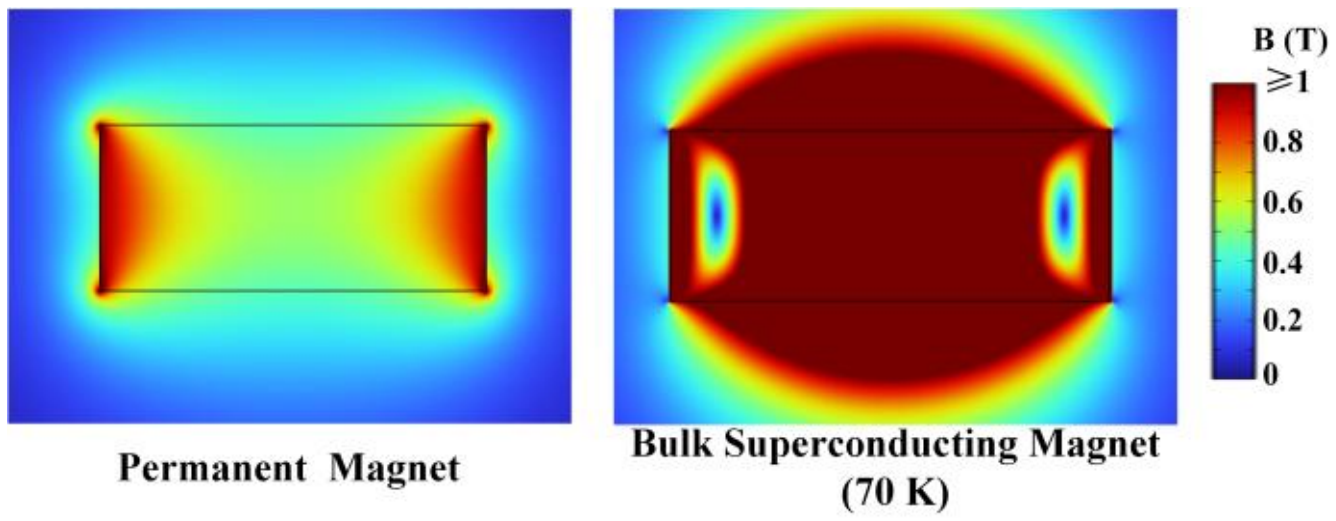

**Fig. 4.** Axial cross-sectional magnetic flux density distributions of the permanent magnet and the bulk superconducting magnet fully magnetised at 70 K.

The calculated axial magnetic field distribution was subsequently imported into the 2D catheter model as the background field. The bulk superconducting magnet was positioned at $\alpha = 90°$, with a magnet-to-catheter distance of $d = 100$ mm, representing a relatively long working distance relevant to deep-body interventions. The resulting catheter deformation is shown in Fig. 5, and the corresponding deflection angles are summarised in Table III. Each coupled simulation typically required more than 24 h to complete.

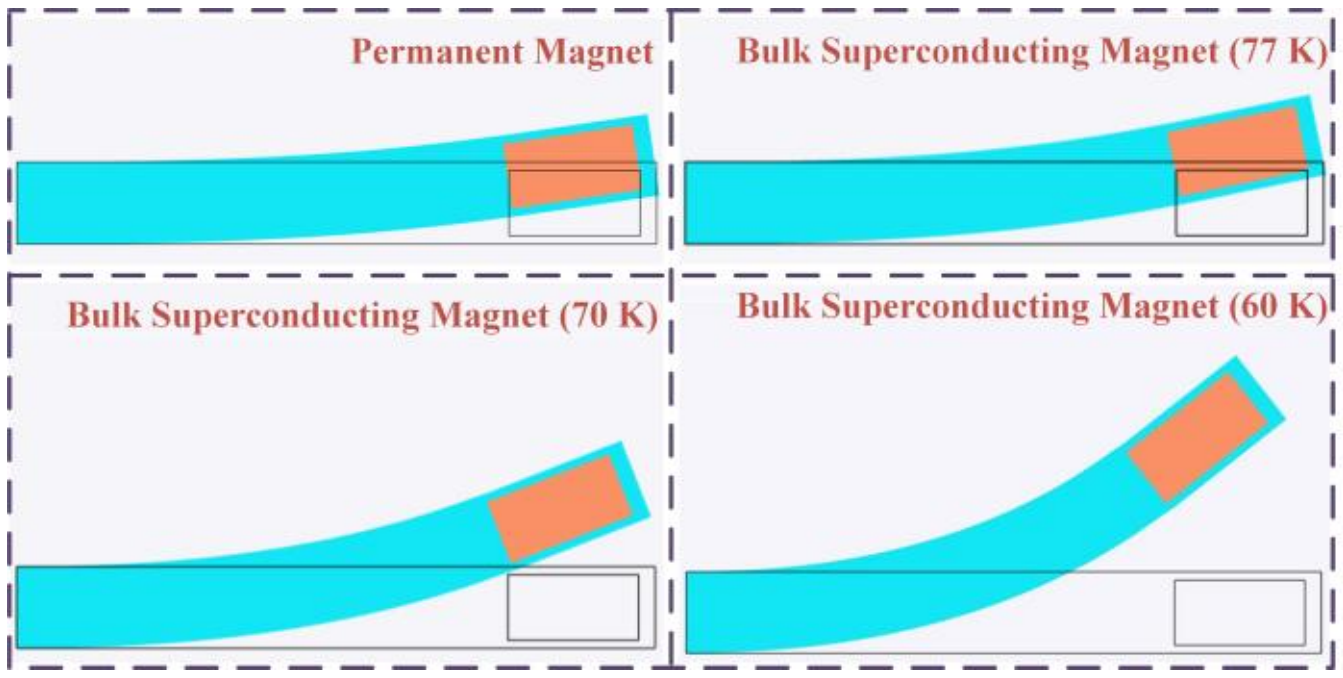

**Fig. 5.** Simulation Results of Magnetic Catheter Deflection

TABLE III
SIMULATED MAGNETIC CATHETER DEFLECTION AT A MAGNET ORIENTATION OF 90° AND A MAGNET-TO-CATHETER DISTANCE OF 100 MM

| Operating Temperature (K) | Magnetic Flux Density at the Top-Surface Centre (T) | Deflection Angle (°) |
| --- | --- | --- |
| Permanent Magnet, N/A | 0.44 | 8.3 |
| 77 | 1.8 | 11.8 |
| 70 | 3.2 | 21.9 |
| 60 | 5.6 | 38.5 |

As shown in Fig. 5 and Table III, lowering the operating temperature increases the trapped magnetic flux density of the fully magnetised bulk superconductor and consequently increases the catheter deflection angle. At 70 K, the bulk superconducting magnet produces a deflection angle approximately 2.6 times that obtained with the permanent magnet, while at 60 K the deflection increases to approximately 4.6 times the permanent-magnet value. These results demonstrate the substantial improvement in long-range catheter actuation that can be achieved by increasing the trapped field of the bulk superconducting magnet.

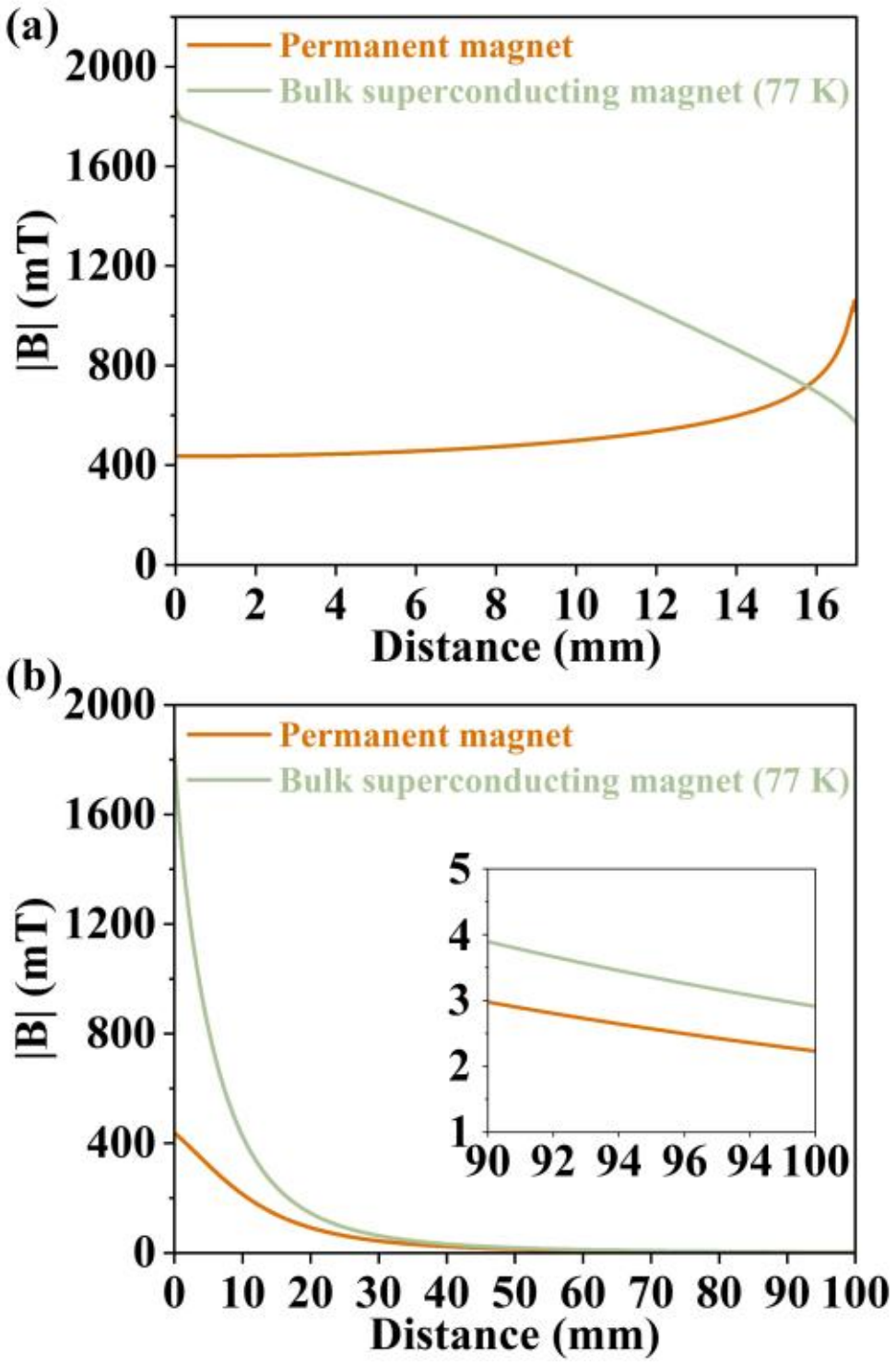

**Fig. 6**. (a) Radial magnetic flux density distributions at the magnet surface. (b) Axial magnetic flux density distributions measured from the centre of the magnet surface.

At 77 K, however, the increase in catheter deflection is relatively modest despite the substantially higher top-surface-centre flux density of the bulk superconducting magnet. This behaviour is mainly attributed to the different spatial field distributions of the two magnets. As shown in Fig. 6 a, the field of the bulk superconducting magnet is strongly concentrated near the surface centre and decreases towards the radial edges, whereas the permanent magnet exhibits a lower central field but higher values towards its radial boundary. Consequently, the field generated by the permanent magnet decays more slowly along the axial direction, as shown in Fig. 6 b. At the catheter location, the permanent magnet provides a magnetic flux density of approximately 2.23 mT with a field gradient of 0.06 T/m, while the 77 K bulk superconducting magnet produces approximately 2.91 mT and 0.08 T/m, respectively. Thus, although the surface-centre magnetic flux density of the bulk superconducting magnet is much higher, the difference in both magnetic flux density and field gradient at the catheter is relatively small. According to Eqs. (1) and (2), the magnetic torque and force depend on the local magnetic flux density and its spatial gradient, which explains the limited increase in catheter deflection at 77 K.

## IV. Conclusion

In this work, a coupled numerical framework was developed to investigate magnetic catheter actuation using bulk superconducting magnets. The catheter model was validated against previously reported numerical and experimental results, showing good agreement over a range of magnetic-field directions. A bulk superconducting magnet with a radius of 17 mm and a thickness of 14 mm was then compared with a permanent magnet of identical dimensions at a magnet-to-catheter distance of 100 mm and a magnet orientation of 90°. Under fully magnetised conditions, lowering the operating temperature substantially increased the trapped magnetic field and catheter deflection. At 70 and 60 K, the bulk superconducting magnet produced deflection angles approximately 2.6 and 4.6 times those obtained with the permanent magnet, respectively.

The results also show that the peak surface magnetic flux density alone does not fully determine long-range catheter actuation. Although the 77 K bulk superconducting magnet exhibits a considerably higher surface-centre field than the permanent magnet, its faster axial field decay limits the corresponding increase in catheter deflection at 100 mm. This highlights the importance of considering both field magnitude and spatial decay when designing superconducting magnetic actuation systems. Overall, the results demonstrate the potential of bulk superconducting magnets to extend the effective working distance of magnetic catheter actuation and provide a basis for integrating high-field superconducting technologies with magnetic medical robotics. Future work will focus on more efficient 3D modelling, broader distance- and orientation-dependent parametric studies, and experimental validation of the proposed actuation concept.